\documentclass[11pt]{article}
\usepackage[a4paper,margin=2.6cm]{geometry}
\usepackage{amsmath,amssymb,amsthm}
\usepackage{graphicx}
\usepackage{hyperref}
\newtheorem{theorem}{Theorem}

\newtheorem{observation}[theorem]{Observation}

\title{Resolution Width Lower Bounds by Computable Fixpoints\\
\large (Proof Pearl)}
\author{Dmitry~V.~Alexandrov\\
HSE University, Moscow, Russia\\
\texttt{dvalexandrov@hse.ru}}
\date{December 2026}

\begin{document}
\maketitle

\begin{abstract}
Classical lower bounds on resolution width rest on substantial theory:
Tseitin contradictions, size--width trade-offs, non-automatizability.
This pearl shows how to obtain such a bound by direct computation
instead.  The recipe is short: compute the fixpoint of a width-capped
resolution closure at minimal fuel; prove that this fixpoint contains
no empty clause; and prove that every refutation within the cap must
land inside it, using monotonicity and a sweep-composition property
rather than more computation.  The absence of the empty clause in the
fixpoint is then a machine-checked width lower bound.  Two instances
are formalised in Rocq: the Tseitin contradiction over $K_{3,3}$ has
resolution width at least five, and on the Tseitin instances
$K_{3,4}$ and $K_{4,4}$ a single frozen sweep proves that the
corresponding verdicts are fuel-independent.  Every step is
machine-checked, with no admitted lemmas.
\end{abstract}


\section{Introduction}

Width is the standard obstruction to efficient resolution
refutations: Tseitin's contradictions~\cite{Tseitin68} already force
unbounded width, Haken's exponential lower bound~\cite{Haken85} and
the width--size framework~\cite{BSW99} explain the complexity of
resolution through it, and non-automatizability
results~\cite{AR01} show that such obstructions cannot be circumvented
by general-purpose search.  Formalising this classical machinery in a
proof assistant is a major undertaking.

This pearl describes a shortcut.  A \emph{width-capped} resolution
system admits only derivations whose clauses have width at most some
fixed $\mathit{cap}$.  Its derivable clauses form a computable
fixpoint, obtained by iterating a resolution sweep until nothing new
appears.  If that fixpoint contains no empty clause, then no
derivation within the cap reaches the empty clause --- and that is a
width lower bound, computed rather than theorised.  The bound is
machine-checked: the computation and its correctness proof are both
inside the prover.

The technique is demonstrated on two results, both verified in
Rocq~\cite{Rocq25}.  First, the Tseitin contradiction over $K_{3,3}$
has resolution width at least five: its width-4 fixpoint, reached in
two sweeps and containing $384$ clauses, has no empty clause
(Theorem~\ref{thm:width}).  Second, a \emph{frozen-closure criterion}
(Observation~\ref{obs:frozen}): if the first sweep adds nothing, the
verdict is fuel-independent, proved once and instantiated for the
Tseitin instances $K_{3,4}$ and $K_{4,4}$.

The pearl is an excerpt of a larger case study, the machine-checked
analysis of the Knowledge Recognition Algorithm as a polynomial-time
3-SAT solver~\cite{Alexandrov27}, where the width-4 cap makes the
$K_{3,3}$ bound the decisive argument.  The complete artefact is
publicly available on Zenodo~\cite{Artifact26}.

\section{The calculus and its machine}

Literals are variables or their complements; a clause is a finite
disjunction of literals, and its width is its length.  The
\emph{resolvent} of two clauses $C_1\cup\{l\}$ and
$C_2\cup\{\bar l\}$ on the pivot $l$ is
$(C_1\cup C_2)$ with duplicates removed and the pivot literals
deleted.  For a cap $\mathit{cap}$ and a variable bound $n$, the
machine maintains a list of clauses and repeatedly performs a
\emph{sweep}: for every pair of present clauses with a complementary
pivot of width allowing it, add the resolvent, provided its width is
at most $\mathit{cap}$ and it is not a tautology.  Tautologies are
pruned at generation time; each clause is stored at most once.  The
closure $\mathit{cl}_{f}$ is the list after $f$ sweeps.

The machine is \emph{complete for the calculus}: every clause
derivable by width-$\mathit{cap}$ resolution with non-tautological
resolvents occurs in $\mathit{cl}_{f}$ for some fuel $f$.  This is
proved by induction on the derivation, using two structural facts
about sweeps: adding fuel never removes clauses
(\emph{monotonicity}), and the closure at fuel $f_1+f_2$ contains the
closures at both $f_1$ and $f_2$.  Conversely, every clause in the
closure is derivable (soundness of the machine): inputs are derivable
by input and weakening, and each sweep only adds resolvents of
derivable parents.

\section{The technique}

The lower-bound method has three steps.

\begin{enumerate}
\item \textbf{Compute the fixpoint at minimal fuel.}  Find fuel $s$
such that the sweep of $\mathit{cl}_{s}$ does not grow
$\bigl(\bigl|\mathit{step}(\mathit{cl}_{s})\bigr|\le
\bigl|\mathit{cl}_{s}\bigr|\bigr)$.  This is a finite computation,
kept as small as possible (Section~\ref{sec:fuel}).
\item \textbf{Prove emptiness of the fixpoint.}  Check that
$\mathit{cl}_{s}$ contains no empty clause --- again a finite
computation.
\item \textbf{Prove that nothing escapes.}  Show that the closure at
every fuel $f$ is contained in $\mathit{cl}_{s}$.  For $f\le s$ this
is monotonicity.  For $f>s$ use a \emph{sweep-composition} property
--- the closure at fuel $f+s'$ is the fuel-$f$ construction applied to
$\mathit{cl}_{s'}$, proved once by induction on $f$ (the sweep of a
closure is included in the next closure) --- together with step~1
every later closure \emph{equals} $\mathit{cl}_{s}$.
\end{enumerate}

Any refutation within the cap must put the empty clause into some
$\mathit{cl}_{f}$; by step~3 it would be in $\mathit{cl}_{s}$; by
step~2 it is not.  Hence no refutation of width $\le\mathit{cap}$
exists, and the resolution width is at least $\mathit{cap}+1$.  Note
what the method avoids: no formalisation of size--width trade-offs,
no completeness theorem for tautology-pruned resolution beyond the
bounded derivation relation itself, and no induction on arbitrary
derivations beyond the single completeness argument of
Section~2.

A useful variant replaces step~1 by a \emph{one-sweep test}:

\begin{observation}[frozen closures]\label{obs:frozen}
If the filtered resolvents of a clause list are all already members
of the list, then its sweep is the identity, and the closure equals
the list at every fuel.
\end{observation}

\begin{proof}
Adding a clause that is already present changes nothing, so the sweep
of such a list returns it unchanged; induction on fuel gives the
equality.
\end{proof}

For an instance whose first sweep is frozen, the verdict is thus
fuel-independent --- no search for the
stabilisation fuel is needed at all.

\section{Case study: the width of $K_{3,3}$}

The Tseitin contradiction over $K_{3,3}$ is a 24-clause, 9-variable
3-CNF: the nine edge variables are coupled by six three-literal parity
constraints, one per vertex of $K_{3,3}$, and the charge vector gives
one vertex an odd charge and the other five even charges.  Summing the
six vertex parities, the vertex sum is odd; but every edge variable
occurs in exactly two vertex triples, so the same sum computed over
edges is even --- a contradiction.  At the cap $\mathit{cap}=4$:

\begin{enumerate}
\item the two-sweep closure $\mathit{cl}_{2}$ has $384$ clauses and
contains no empty clause;
\item the sweep of $\mathit{cl}_{2}$ does not grow;
\item the sweep-composition property holds (it is instance-generic).
\end{enumerate}

\begin{theorem}\label{thm:width}
$K_{3,3}$ admits no tautology-free resolution refutation of width
$\le4$: its resolution width is at least $5$.
\end{theorem}

\begin{proof}
Suppose such a refutation existed.  By completeness of the machine
for the calculus, the empty clause would occur in $\mathit{cl}_{f}$
for some $f$.  If $f\le2$, monotonicity places it inside
$\mathit{cl}_{2}$, contradicting fact~1.  If $f>2$, fact~3 and
fact~2 make $\mathit{cl}_{f}$ equal $\mathit{cl}_{2}$ --- the same
contradiction.
\end{proof}

\begin{figure}[h]
\centering
\includegraphics[width=0.62\textwidth]{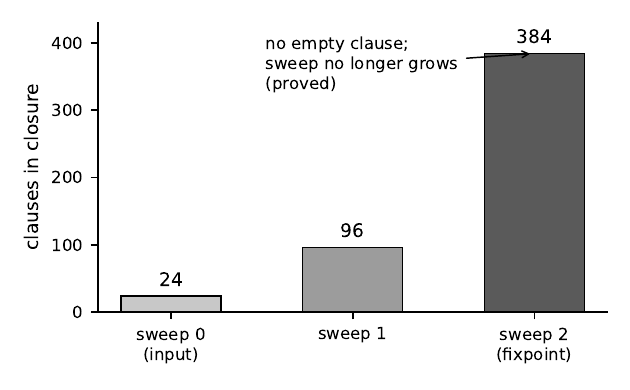}
\caption{Growth of the width-4 closure of $K_{3,3}$: two sweeps take
the input's 24 clauses to a provably stable 384-clause fixpoint with
no empty clause.}
\label{fig:growth}
\end{figure}

Figure~\ref{fig:growth} shows the closure growth: the input's 24
clauses grow to the 384-clause fixpoint in two sweeps.  The pruning
of tautologies is harmless for the bound: the parents of an empty
resolvent are never tautological, so pruning cannot create a spurious
empty clause.  What the method does not claim is the classical
completeness of tautology-pruned resolution in general --- the bound
is relative to the tautology-free calculus, which is exactly the
calculus the width-capped machine implements.

\section{Second idea: frozen verdicts}

The Tseitin instances $K_{3,4}$ (40 clauses) and $K_{4,4}$ (64
clauses) behave differently: their width-4 filtered resolvent set at
the input is \emph{empty},
and Observation~\ref{obs:frozen} applies.  The closure provably
equals the input, so the machine's verdicts on these instances cannot
change with more fuel.  The criterion turns ``we computed the sweep
and it added nothing'' into a proof, replacing any search for the
stabilisation fuel by one sweep.

\section{Small-fuel discipline}\label{sec:fuel}

One Rocq-specific lesson makes the technique practical.  Computations
inside proofs are rechecked by the kernel at \texttt{Qed}: a closure
computation with large fuel evaluates instantly on the virtual
machine but can take minutes in the kernel recheck.  All closure
computations therefore use minimal fuel (here: two sweeps, after
which monotonicity and sweep-composition take over), and every
fuel-independence claim is \emph{proved} rather than computed.  The
general pattern is worth stating explicitly: compute as little as
possible, and prove the rest by structural properties of the
iteration.  The same discipline applies to extraction: a top-level
definition without arguments is evaluated at OCaml module
initialisation, so extracted computations take a unit argument and
initialisation does no work.

\section{Related work}

Width lower bounds are classical~\cite{Tseitin68,Haken85,BSW99}, and
width-obstructed formulas are not automatizable~\cite{AR01}; the
pearl does not reprove any of this theory, it computes one instance
of it.  The machine-checked setting follows the broader programme of
certified SAT tooling~\cite{Bryant25}; the present certificate ---
an absent empty clause in a computed fixpoint --- is produced entirely
inside one proof assistant.  The full case study, including the
incompleteness consequences for the Knowledge Recognition
Algorithm~\cite{KRA}, appears in the companion
article~\cite{Alexandrov27}.

\section{Conclusion}

Bounded-width resolution has a computable fixpoint, and that fixpoint
is a certificate of width lower bounds.  The recipe --- minimal-fuel
computation, emptiness check, monotonicity plus sweep-composition ---
is short, instance-generic in its structural parts, and fully
machine-checked.  Natural next steps: parametric families of Tseitin
contradictions, with the stabilisation fuel and the width bound
derived from treewidth, and a reusable Rocq library for
width-capped closures.

\section*{Declarations}

\noindent\textbf{Data availability.}  The complete artefact (Rocq
source, OCaml extraction, verification and figure scripts) is archived
on Zenodo under DOI 10.5281/zenodo.25099845~\cite{Artifact26}; all
results are reproducible with \texttt{make check} and
\texttt{make extract}.

\medskip
\noindent\textbf{Funding.}  This work is an output of a research
project implemented as part of the Basic Research Programme at the
National Research University Higher School of Economics (HSE
University).  The computational experiments used the computing
resources of the HSE University Research and Educational Laboratory of
Cloud and Mobile Technologies.

\medskip
\noindent\textbf{Declaration on the use of AI tools.}  During the
preparation of this work, the author used large language models
(DeepSeek, GLM, and Kimi Code) for generating and debugging Rocq and
Python code, creating tests and scripts, and optimising algorithms.
They were also used for language polishing and stylistic refinement of
the manuscript, for LaTeX code debugging, and for literature search,
review, and summarisation.  The author reviewed and edited all outputs
as needed and takes full responsibility for the content of the
published article.

\medskip
\noindent\textbf{Competing interests.}  The author has no competing
interests to declare that are relevant to the content of this article.

\end{document}